\documentclass[11pt]{article}
\usepackage[T1]{fontenc}
\usepackage[utf8]{inputenc}
\usepackage{lmodern}
\usepackage[margin=1in]{geometry}
\usepackage{amsmath,amssymb,booktabs,graphicx,enumitem,microtype}
\usepackage[numbers,sort]{natbib}
\usepackage[skip=6pt]{caption}
\usepackage[colorlinks=true,allcolors=blue!50!black,pdfauthor={Mohammad Shahab Uddin and A M Mahmud Chowdhury},pdftitle={Shared DP Noise Inflates Shadow-Model Privacy Audits of Differentially Private LLM Adaptations}]{hyperref}
\usepackage{xcolor,array}

\newcommand{\eps}{\varepsilon}
\newcommand{\e}[1]{$\eps{=}#1$}
\newcommand{\seed}{\texttt{-{}-seed}}
\newcommand{\shared}{\texttt{shared}}
\newcommand{\chgboth}{\texttt{chgboth}}
\newcommand{\chgnoise}{\texttt{chgnoise}}
\newcommand{\chgorder}{\texttt{chgorder}}

\title{Shared DP Noise Inflates Shadow-Model Privacy Audits\\ of Differentially Private LLM Adaptations}
\author{Mohammad Shahab Uddin$^{1,*}$ \quad A M Mahmud Chowdhury$^{2}$\\[6pt]
\small $^{1}$Department of Mathematics and Computer Science,\\
\small Southwest Minnesota State University, Marshall, MN 56258, USA\\[3pt]
\small $^{2}$Department of Cybersecurity,\\
\small State University of New York (SUNY) Canton, Canton, NY 13617, USA\\[6pt]
\small $^{*}$Corresponding author: \texttt{mohammad.shahab@smsu.edu}\\
\small $^{2}$\texttt{chowdhuryam@canton.edu}}
\date{}

\begin{document}
\maketitle

\begin{abstract}
Shadow-model membership inference attacks (MIAs), such as RMIA and the reference attack, are widely used to audit differentially private (DP) training. The goal of such an audit is to measure what an attacker can learn without knowing the randomness used in training, which is also the assumption behind the DP-SGD guarantee. However, if the shadow model is trained with the target's DP noise, this is no longer what the audit measures. In this paper, we study the effect of shared noise on audits of DP-adapted language models. For last-layer adaptation of Pythia-1B at \e{0.1}, the RMIA AUC is 0.73 when target and shadow use the same seed, and drops to 0.51 when we change only the shadow's seed. The size of the effect depends on the adaptation method and its configuration. At \e{8} and with default settings, it is largest for the last layer, smaller for LoRA and smallest for prefix tuning on all three Pile subsets we test. However, once we tune prefix tuning to the validation loss published by a recent benchmark, the inflation on GitHub grows to 0.23. We also observe the effect on two more model families, GPT-Neo 125M and OLMo 1B. To find the cause, we re-seed the shadow's noise and batch order separately. Changing the noise alone reproduces the full drop, while re-seeding the batch-order generator alone has no measurable effect. A direct comparison of the noise tensors confirms that, with a shared seed, the shadow receives the target's Gaussian draws, whereas the batch orders already differ because the GitHub halves differ in size. At \e{0.1} and \e{1}, the shared-seed AUC even exceeds the largest AUC that any test on a single $\eps$-DP model can reach, which gives us a cheap, one-sided check for shared randomness at small privacy budgets. It cannot flag anything at \e{8}, where the ceiling is close to 1. Shared initialisation is known to inflate attacks on non-private models, and a concurrent preprint reports fixed-seed noise in audits of small DP learners. Here we measure the effect for DP-SGD adaptation of LLMs, and we recommend using an independent noise seed for every shadow model. As a case study, we look at the benchmark's released code, where a shared seed is the default. Its published RMIA AUCs are close to our shared-seed values in several settings, including tuned prefix tuning and LoRA at \e{8}, but not in all of them. This does not establish which seeds the published runs used. Our experiments are small, and those on language models use a single code base.
\end{abstract}

\section{Introduction}

What can an attacker learn about the training data of a language model that was adapted with differential privacy? Differentially private stochastic gradient descent (DP-SGD)~\cite{abadi} answers this question with a guarantee, which holds as long as the attacker does not know the random noise that was added during training. The guarantee is worst-case and often loose, so practitioners usually complement it with an empirical audit based on membership inference. The strongest practical audits train \emph{shadow} (or reference) models and compare the target's behaviour to theirs, e.g., LiRA~\cite{lira} and RMIA~\cite{rmia}. For large language models, a recent benchmark of private adaptation methods is built on audits of this kind~\cite{marek}. A DP-SGD guarantee can also fail in practice if the noise is predictable, for example if its seed is derived from the server time in a federated-learning library~\cite{prabhu}.

Now suppose that the shadow model is trained with exactly the same random numbers as the target. The audit still runs and still returns an AUC, but it is no longer clear what this number means. A shadow model is supposed to stand in for an attacker who \emph{cannot} reproduce the target's training randomness. For DP training this requirement is concrete, since the guarantee only protects against an adversary who does not know the noise. A shadow that receives the target's noise therefore hands the attacker the very secret on which the guarantee relies.

Similar effects have been seen in other settings. For non-private networks, shadows that share the target's weight initialisation are known to be much better aligned with it~\cite{cretu}. A concurrent preprint reports that fixing one seed gives identical noise to all audit models of an output-perturbation learner~\cite{nikolaou}. However, to our knowledge, nobody has measured how this plays out for DP-SGD adaptation of language models, or which of the random streams is to blame.

In this paper, we measure the effect directly. We adapt Pythia language models with DP and change nothing but the shadow's random streams. On Pythia-160m at \e{0.1}, changing the shadow's seed lowers the shadow-based AUC from 0.68 to 0.51. On Pythia-1B, the RMIA AUC goes from 0.731 to $0.507\pm0.007$ over five seeds. At \e{8} we see the same behaviour on three Pile subsets, where the effect is large for the last layer and for LoRA. For prefix tuning it is small with the launcher's default settings, but large (0.23) once we tune it to the benchmark's validation loss. The effect also appears in two more model families, GPT-Neo 125M and OLMo 1B (Sections~\ref{sec:peft}, \ref{sec:datasets}, \ref{sec:neo} and~\ref{sec:case}).

A seed controls more than one source of randomness, so we also ask which one matters. To find out, we change the shadow's noise stream and order stream separately, in a grid of 3 datasets, 3 privacy budgets and 2 seeds. Sharing the \emph{noise} produces the whole inflation, while re-seeding only the order generator changes nothing. We also compare the realised noise tensors directly and confirm that a shared seed gives the shadow the target's noise draws (Section~\ref{sec:tensors}). The same check shows that the GitHub halves differ in size in this code, so the batch orders already differ under a shared seed, and we did not test an identical order there. In our standalone replication, where the halves have equal size, an identical order with independent noise gives no inflation (Section~\ref{sec:standalone}). Earlier work on shared randomness looks at initialisation and order for non-private models~\cite{cretu}, but we are not aware of a similar split between noise and order for DP-SGD shadows.

We also find a simple way to spot the problem. At \e{0.1} and \e{1}, the shared-seed AUC is higher than the maximum AUC of any test on a single $\eps$-DP model, while shadows with independent seeds stay below it. This leads to a lightweight protocol of four checks. Independent shadow seeds remove the problem in the benchmark's code, and the other three checks detect it: a generator-fingerprint and noise check, the ceiling as a one-sided sanity check at small $\eps$, and a comparison of shared and independent seeds over several shadow seeds. We have tested the protocol in only one code base and do not claim that it is a standard.

We then use a recent benchmark of empirical privacy by Marek et al.~\cite{marek} as a case study. In its released code, target and shadow share the default \seed{} 42. Our shared-seed values are close to the published RMIA AUCs in some settings and far from them in others, so the published numbers neither show nor rule out a shared seed (Section~\ref{sec:case}).

Finally, we check how general the problem is. A standalone script in PyTorch and Opacus, which uses none of the benchmark's code, reproduces the effect on a small problem (Section~\ref{sec:standalone}). We also read the seeding code of six other public tools (Section~\ref{sec:tools}). In one of them, \texttt{privacy-estimates}, target $i$ and shadow $i$ appear to receive the same seed in its black-box game, and a second tool would do so after a one-line change. We only read the code and did not run it. On this evidence, a shared seed is an easy pitfall, but our sample is too small to say how common it is.

\section{Background and related work}

\paragraph{Shadow-model audits} The idea of training shadow models to attack a target goes back to Shokri et al.~\cite{shokri}. Later methods calibrate the membership score for each example~\cite{watson,ye}, and reach high power at low false-positive rates using many shadow models (LiRA~\cite{lira}) or only a few (RMIA~\cite{rmia}). The connection between membership advantage and the DP parameter is also well known~\cite{yeom}. In the shadow-model papers, the shadow models play the role of an attacker who knows the training algorithm and has data from the same distribution, but who does not know the randomness of the target's run. We did not find this assumption stated in terms of seeds or initialisation in any of them; shadow models are treated as independent draws. Ye et al.~\cite{ye} come closest, as their formal game draws fresh randomness for training.

\paragraph{Membership inference on LLMs} Evaluating membership inference at the scale of LLMs has proven to be difficult. Attacks on pretrained models can be matched or beaten by blind baselines~\cite{das}, often barely beat chance~\cite{duan}, and are often tested on data where members and non-members come from different distributions~\cite{meeus}. Hayes et al.~\cite{hayes} train 128 reference models for LLMs that are pre-trained from scratch, and show that per-example outcomes are noisy across \emph{target} seeds. Unlike our work, they do not consider a seed that is shared between the target and the references.

\paragraph{Benchmarks for private adaptation} Our experiments build on the benchmark of Marek et al.~\cite{marek}, which first appeared in an earlier workshop version~\cite{rossi}. They measure the empirical privacy of prefix, LoRA, head and full fine-tuning of Pythia and other models under DP at several values of $\eps$. For this they use RMIA with one offline shadow model, a reference attack that calibrates with the pretrained model, and Min-K\%. The paper describes the shadow as ``trained in the same way as the target model, but on a different split'', and we found no mention of seeds in the main text or the appendix. PrivAuditor~\cite{privauditor} is a related benchmark that covers the data-protection risks of adaptation techniques. DP adaptation itself is studied in~\cite{li,yu}. DP-SGD is due to Abadi et al.~\cite{abadi}, and we use the implementation in Opacus~\cite{opacus}.

\paragraph{DP auditing} Jagielski et al.~\cite{jagielski} and Nasr et al.~\cite{nasr21,nasr23} audit DP training by training models. More recent variants need only one run or black-box access~\cite{annamalai24,steinke}. For LLMs, Panda et al.~\cite{panda} audit with canaries and no shadow models, while other recent work audits LoRA fine-tuning with synthetic canaries~\cite{mitchell} or compares DP fine-tuning methods under privacy attacks~\cite{du}. Annamalai et al.~\cite{annamalai25} organise the threat models of DP audits, and Cebere et al.~\cite{cebere} study the hidden-state threat model, where the adversary sees only the final model, not the intermediate updates. Cebere et al.~\cite{cebere26} fix the randomness across neighbouring datasets on purpose to find bugs in DP libraries, Opacus among them. In our setting, the randomness is shared unintentionally between target and shadow, and it inflates the audit. Audits that train many models rely on fresh randomness in each run (the one-run audit of Steinke et al.~\cite{steinke} needs no repeated training), but none of those we checked discusses what happens if the audited runs share the noise. Unlike these works, we study an \emph{empirical} audit with a shadow-based MIA, rather than a lower bound on~$\eps$.

\paragraph{Shared randomness in shadow models} We found no earlier work that makes our observation for DP-SGD, but two papers are close to ours. Cretu et al.~\cite{cretu} train white-box shadow models for non-private classifiers and let them differ from the target in data, initialisation, batch order and dropout. They find that a shadow with the same initialisation as the target is far better aligned with it, and that this makes the attack stronger. For example, the AUC of their second-to-last-layer attack on CIFAR10 is 0.750 with a shared initialisation and 0.509 when all seeds are different. Batch order alone, on the other hand, matters little for this misalignment. DP-SGD appears only in their appendix, at \e{50}, where the attacks are near chance, and shared noise is not studied.

Concurrent to our work, Nikolaou~\cite{nikolaou} runs a LiRA audit on small DP learners and reports that, with a fixed seed, an output-perturbation learner adds identical noise to every audit model. This gives an $\eps$ lower bound of 1.96 at nominal \e{1}, compared to at most 0.55 for any of the six combinations of learner and budget (three DP learners, $\eps\in\{1,8\}$) audited with fresh randomness. The abstract already states the general rule that privacy audits need a new random seed for every model, so we do not claim this rule as new. However, the fixed-seed result is a single control on one learner (output perturbation). We did not find a fixed-seed control for DP-SGD, for sharing between a target and its shadow models, or for batch order. The audit is also described there as a heuristic lower bound that shares shadow statistics across selections.

Our result can be seen as the noise analogue of what Cretu et al.\ found for initialisation, and was obtained independently of Nikolaou. We differ from both in the setting, i.e., DP-SGD adaptation of LLMs in the code of a published benchmark, and we add the split into noise and order and the comparison with the single-model ceiling. Our results agree in direction with both papers. Wang et al.~\cite{wang} also vary seeds, but these are attack seeds against a single target, so sharing between target and shadow is not tested.

\paragraph{Seeds, data order and nondeterminism} It is well documented that seeds matter in deep learning. Weight initialisation and data order both contribute substantially to the variance of fine-tuned language models~\cite{dodge}. Seeds also change the behaviour of NLP classifiers~\cite{madhyastha}, and even tiny changes in the initialisation or the training pipeline can lead to models with substantially different parameters and behaviour~\cite{summers}. This line of work is about the variance of an evaluation across seeds, and it supports the view that seed handling should be reported. Our setting is different, as here one seed is shared between the audited model and the models of the attacker.

\paragraph{Other pitfalls in empirical privacy evaluation} Aerni et al.~\cite{aerni} point out that weak or non-adaptive attacks, average-case aggregation and weak baselines can all make the evaluation of a privacy defense misleading. Wang et al.~\cite{wang} show that repeated runs of the same attack disagree on which examples are vulnerable, and J\"alk\"o et al.~\cite{jalko} show that drawing shadow datasets from a finite superset inflates vulnerability estimates. For classifiers rather than language models, Jebreel et al.~\cite{jebreel} find that LiRA is less effective than earlier work suggested once the evaluation makes more realistic assumptions, i.e., anti-overfitting, transfer learning and shadow-based thresholds. Shared randomness between target and shadow is another pitfall of this kind, which these papers do not cover.

\paragraph{DP-SGD implementation details} Whether the nominal $\eps$ describes an implementation depends on details such as the batch sampler. In particular, the accounting for Poisson subsampling does not cover shuffled fixed-size batches~\cite{chua,annamalai26}, and sampling fixed-size batches without replacement can give different guarantees from Poisson sampling~\cite{lebeda}. The difference can be large. This affects how literally one can read the ceiling that we use below, and we come back to it in Section~\ref{sec:limits}.

\paragraph{Hypothesis-testing view of DP} An $\eps$-DP mechanism constrains every membership test through the trade-off between its false-positive and false-negative rates~\cite{dong,kairouz,wasserman}. We use this to derive the maximum AUC of a test on a single model (Appendix~\ref{app:ceiling}). Thudi et al.~\cite{thudi} arrive at the same expression as a bound on the positive accuracy of a membership attack at a prior of one half. Rezaei and Gao~\cite{rezaei} state the same expression as an AUC bound for inferring a binary attribute from DP reports. We did not find it used as a sanity check for shadow-model audits.

\section{Setup}

\paragraph{Code and models} We use the benchmark's released code~\cite{marek} at commit \texttt{48ab5a0}, with its pinned environment, and modify it only for the seed interventions described below. We run the main grid on Pythia-160m and use Pythia-1B to check the results at a larger scale~\cite{biderman}, with the Hugging Face checkpoints \texttt{EleutherAI/pythia-160m} and \texttt{EleutherAI/pythia-1b}. In the grid we adapt only the last layer (i.e., the head) using DP-SGD through Opacus~\cite{opacus}, with the benchmark's hyperparameters: a learning rate of $10^{-3}$, one epoch, a batch size of 8 with gradient accumulation 8 (effective batch 64), a per-sample clipping norm of 0.1 and a weight decay of 0.01. The DP unit is a 256-token chunk. For Pythia-1B we also run full fine-tuning, with batch size 2 and accumulation 32. The data are three subsets of the Pile~\cite{pile}, namely GitHub, HackerNews and arXiv (validation split), and the privacy budgets are $\eps\in\{0.1,1,8\}$.

\paragraph{Attack and metrics} We train the target with \texttt{shadow\_id}\,0. The benchmark's MIA script then pairs it with the reference model of \texttt{shadow\_id}\,1, which is trained on the complementary data split. We report the AUC of two attacks that use this shadow. The first is the shadow-based reference attack, which divides the negative loss by the shadow's loss. This differs from the benchmark's ``Reference'' attack, which calibrates with the pretrained model. The second is RMIA (\texttt{rmia\_pop\_0.0\_2.0}). As a control, we report the AUC of the single-model loss attack, which uses no shadow model. We also report the TPR at 1\% FPR.

\begin{figure}[t]
\centering
\includegraphics{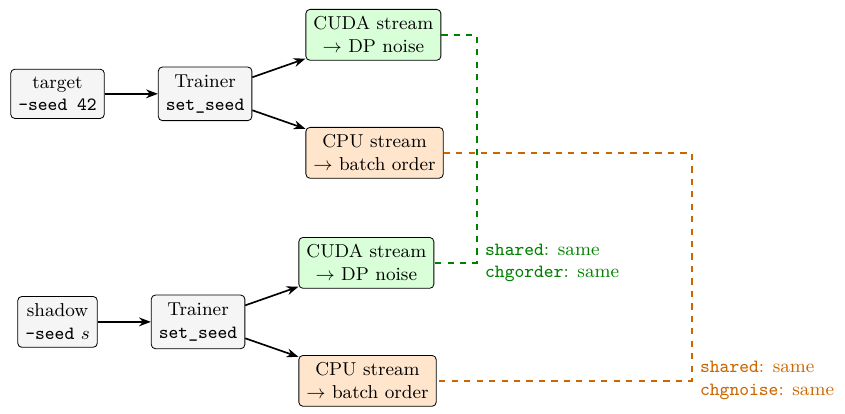}
\caption{Target and shadow can share randomness in two places in the released code. In \shared{} ($s{=}42$), both generator streams are the same, although the realised batch orders still differ (Section~\ref{sec:tensors}). We change both in \chgboth{}, only the CUDA stream in \chgnoise{}, and only the CPU stream in \chgorder{}.}
\label{fig:streams}
\end{figure}

\paragraph{Random streams} In the released code, the Hugging Face \texttt{Trainer} re-seeds Python, NumPy and PyTorch from \seed{} (default 42) when it is constructed. This overwrites an earlier module-level call to \texttt{set\_seed} in the training script. The launch script that trains target and shadow does not pass a seed, so both use the default. Two random streams depend on this seed (Figure~\ref{fig:streams}). The Gaussian noise of DP-SGD is drawn from the CUDA global generator, because the Opacus optimizer takes an optional noise generator that defaults to \texttt{None}. The batch order is drawn from the CPU generator. We confirm both empirically with the fingerprints described below. The complementary data split uses a separate fixed seed (42), which we never change. Its two halves differ in size (1841 and 1765 records on GitHub). With a shared seed, the generator states are therefore the same but the shuffles are not (Section~\ref{sec:tensors}).

We always train the target with the default seed, and define four \emph{arms} for the shadow model:
\begin{itemize}[itemsep=2pt]
\item \shared: the shadow uses the same seed as the target, which is the default of the released code.
\item \chgboth: we change only the shadow's \seed{} (to $s$), which changes both streams.
\item \chgnoise: we re-seed the shadow's CUDA generator with $s$ right before training and leave the CPU stream as it is.
\item \chgorder: we re-seed the shadow's CPU generators with $s$ right before training and restore the CUDA state, so that the noise stream stays the same.
\end{itemize}
To verify each intervention, we log a fingerprint of the CPU and CUDA generator states before training (Appendix~\ref{app:fingerprints}). For each dataset and $\eps$, we run the \shared{} arm once and the other three arms with seeds $s\in\{101,102\}$. This gives 7 shadow models and 7 attacks per cell, and 63 attacks in total.

\section{Results}

We first check that the shadow's seed matters, and then find out which random stream is responsible, also comparing the noise tensors directly. After that, we test whether the effect holds for a larger model, for other adaptation methods and datasets, and for two more model families. We then compare our numbers with those published by the benchmark. Finally, we reproduce the effect outside the benchmark's code and look at how other public tools seed their models.

\subsection{Changing the shadow's seed}

We begin with the simplest test: we run the same code twice and change only the shadow's seed. For Pythia-160m with last-layer adaptation on GitHub at \e{0.1}, the shared-seed shadow gives a reference-attack AUC of 0.674 (RMIA 0.667). With \seed~\texttt{123} the AUC drops to 0.509, and with \seed~\texttt{7} to 0.508. For comparison, the single-model loss control is at 0.514, so almost all of the attack's advantage is gone. The seed has to be changed through the flag. Re-seeding the shadow before the \texttt{Trainer} is built has no effect (the AUC is identical to four decimals), because the \texttt{Trainer} re-seeds from \seed.

\subsection{Noise or batch order?}

\begin{figure}[t]
\centering
\includegraphics{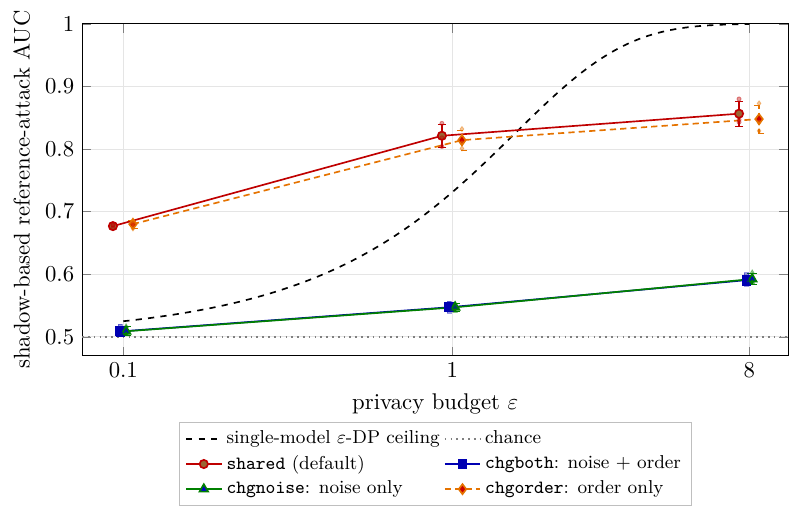}
\caption{Shadow-based reference-attack AUC for different privacy budgets (Pythia-160m, last-layer adaptation). Markers show the mean over three Pile subsets and two shadow seeds (one run per cell for \shared). Error bars show the standard deviation across the three subsets, and faint dots show the individual subsets. Points are shifted horizontally for readability. The dashed line is the maximum AUC of any test against a single pure $\eps$-DP model (Appendix~\ref{app:ceiling}). The curves of \chgboth{} and \chgnoise{} nearly coincide.}
\label{fig:grid}
\end{figure}

\begin{table}[t]
\centering
\caption{Mean reference-attack AUC over three Pile subsets (and two seeds for the arms with a changed seed), where $\pm$ is the standard deviation across subsets. ``Ceiling'' is the maximum AUC of any test against a single pure $\eps$-DP model. The single-model loss control, which uses no shadow, stays near 0.5.}
\label{tab:grid}
\small
\begin{tabular}{@{\hspace{6pt}}lccccc@{\hspace{6pt}}}
\toprule
$\eps$ & \shared & \chgboth & \chgnoise & \chgorder & Ceiling\\
\midrule
0.1 & $0.6769\pm0.0027$ & $0.5087\pm0.0075$ & $0.5089\pm0.0073$ & $0.6801\pm0.0066$ & 0.525\\
1 & $0.8212\pm0.0188$ & $0.5473\pm0.0065$ & $0.5472\pm0.0058$ & $0.8142\pm0.0162$ & 0.731\\
8 & $0.8565\pm0.0201$ & $0.5906\pm0.0078$ & $0.5924\pm0.0088$ & $0.8479\pm0.0225$ & 1.000\\
\bottomrule
\end{tabular}
\end{table}

\begin{figure}[t]
\centering
\includegraphics[width=\linewidth]{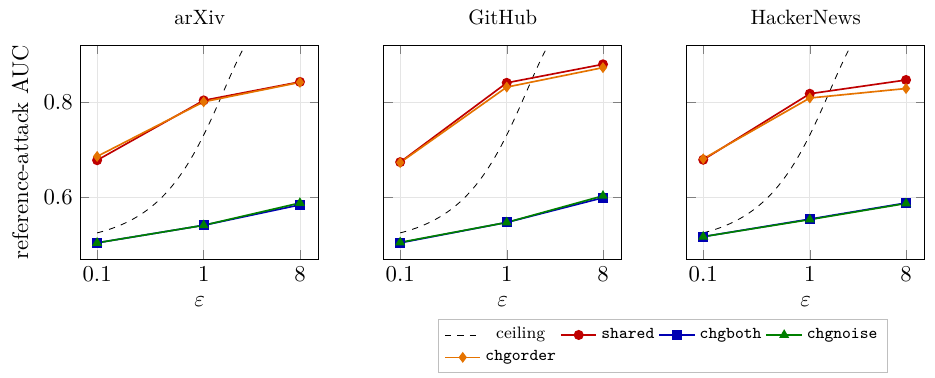}
\caption{Results on each Pile subset (Pythia-160m, last layer). We show the reference-attack AUC against $\eps$, averaged over two shadow seeds (one run for \shared). The order of the arms is the same on all three subsets. We clip the ceiling (dashed) at 0.92 for the plot, and it reaches 0.9997 at \e{8}.}
\label{fig:subsets}
\end{figure}

\begin{figure}[t]
\centering
\includegraphics{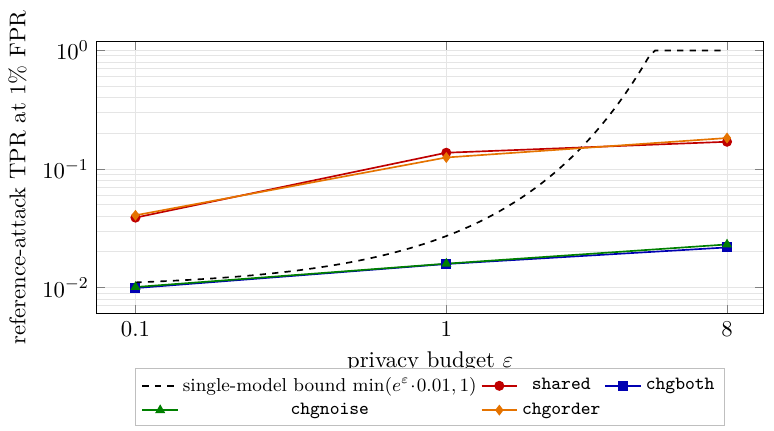}
\caption{Reference-attack TPR at 1\% FPR, averaged over subsets and seeds. For a single $\eps$-DP model, the TPR is at most $e^{\eps}\cdot\mathrm{FPR}$ (dashed), which is 0.011 at \e{0.1}, 0.027 at \e{1}, and uninformative at \e{8}. Shadows with shared noise exceed this bound at 0.1 and 1, while shadows with independent noise do not.}
\label{fig:tpr}
\end{figure}

Changing the seed affects both the noise and the batch-order generator, so the test above does not tell us which one causes the drop. Figure~\ref{fig:grid} and Table~\ref{tab:grid} show the results when we change them separately. At every $\eps$, we cannot distinguish \chgnoise{} from \chgboth{}, nor \chgorder{} from \shared. For example, at \e{0.1} the shared-seed AUC is 0.677. It falls to 0.509 when we change the noise, but stays at 0.680 when we re-seed only the batch order.

The same pattern appears on all three datasets (Figure~\ref{fig:subsets} and Appendix~\ref{app:perdataset}). The per-dataset values of \chgnoise{} are within 0.004 of \chgboth{} in every cell. Those of \chgorder{} are within 0.02 of \shared{} everywhere, and within 0.01 in eight of the nine cells. On average, \chgorder{} differs from \shared{} by at most 0.009 (Table~\ref{tab:grid}). The grid has one shared run per cell, so we cannot separate this difference from run-to-run variation. For comparison, the replicates on Pythia-1B in Section~\ref{sec:case} vary by at most 0.013 between runs. The loss control does not use a shadow and stays between 0.49 and 0.52 in every run, with dataset means of 0.496 on arXiv, 0.515 on GitHub and 0.493 on HackerNews. We reach the same conclusion with the RMIA AUC, which at \e{0.1} is 0.673 for the shared arm, 0.510 when only the noise changes and 0.674 when only the order changes, as well as with the TPR at 1\% FPR (Figure~\ref{fig:tpr}).

One caveat applies to the order-only arm. Because the GitHub halves differ in size, the shadow's batch order already differs from the target's in the \shared{} arm (Section~\ref{sec:tensors}). This arm therefore tests whether the order generator matters, not whether an identical order would.

\subsection{Comparing the noise tensors directly}
\label{sec:tensors}

\begin{table}[t]
\centering
\caption{The shadow's standardised DP noise compared to the target's, using the first 2000 values per step and the first 27 of the target's 28 steps (Pythia-160m, last layer, GitHub, \e{8}). Each row is one run.}
\label{tab:tensors}
\small
\begin{tabular}{@{\hspace{6pt}}lccc@{\hspace{6pt}}}
\toprule
Shadow & Steps & Correlation per step (min to max) & Largest difference\\
\midrule
shared seed & 27 & $1.000000$ to $1.000000$ & $4.6\times10^{-7}$\\
changed seed (11) & 27 & $-0.057$ to $0.046$ & $6.8$\\
\bottomrule
\end{tabular}
\end{table}

The generator fingerprints show that the random states coincide before training, but not that the noise drawn during training does. To check this, we wrap the function that Opacus calls to draw the noise at every optimizer step. Our probe logs the first 2000 values of each noise tensor and its standard deviation, as well as the index list of every batch. We run it on three short trainings with the launcher defaults (Pythia-160m, last layer, GitHub, \e{8}, one epoch): the target, the shared-seed shadow and a shadow with \seed{} 11. For each step, we divide the noise by its standard deviation and compare the shadow to the target.

The shared-seed shadow receives the target's Gaussian draws at every step (Table~\ref{tab:tensors}), up to floating-point precision, while the draws with a changed seed are uncorrelated. The two noise tensors are still not bit-identical. The noise multiplier is calibrated to each run's sampling probability, which depends on the size of its data half (1841 and 1765 records). As a result, the standard deviations are 0.04491 and 0.04505, so the shadow gets the target's noise up to a 0.3\% difference in scale.

The difference in size also changes the shuffles. With a shared seed, none of the 216 compared batches contain the same indices in target and shadow, and the same is true for the changed seed. The batch order is thus not shared, even though the CPU generator state is. This matters for how we read the results of the previous section. The \shared{} arm shares the noise but not the order, and the order-only arm re-seeds a generator whose realised order was already different. Our data show that sharing the noise is enough to reproduce the whole inflation, without an identical order. They do not show that an identical order would add nothing in the benchmark's code. Testing this would require data halves of equal size, which we did not run there. Our standalone replication (Section~\ref{sec:standalone}) does test an identical order with halves of equal size, and finds that it adds nothing. The check logs only 2000 values per step and covers one model, one dataset and one setting. We ran it on GitHub, where we measured the sizes of the halves.

We rewrote the probe for the supplement and repeated the three trainings on an NVIDIA L4 (Table~\ref{tab:tensors} shows the original A100 run). The result is the same. The shared-seed correlation is 1.000000 at every step, with a largest difference of $4.8\times10^{-7}$, while the changed-seed correlation lies between $-0.041$ and $0.047$, with a largest difference of 6.3. The ratio of the standard deviations is 1.0032, and none of the logged batches is identical between the target and either shadow. The repeat logs 224 target batches, whereas the original run compared 216. This matches our setup of 8 batches per optimizer step (batch size 8, accumulation 8). The target's 28 steps give 224 batches, and the original run compared the first 27 steps, i.e., 216 batches. The difference does not affect the conclusion.

\subsection{Results at the benchmark's scale}

\begin{table}[t]
\centering
\caption{Pythia-1B on GitHub at \e{0.1}, with one run per row. We report the reference-attack AUC, the RMIA AUC and the reference-attack TPR at 1\% FPR when the shadow's seed is shared or changed to one of five values. ``Changed, mean $\pm$ sd'' is the mean and standard deviation over these five seeds. In the ``noise only'' and ``order only'' rows, we change only the DP noise stream or only the batch-order stream (seeds 11 and 12), and the other stream is still shared with the target.}
\label{tab:1b}
\small
\begin{tabular}{@{\hspace{6pt}}llccc@{\hspace{6pt}}}
\toprule
Adaptation & Shadow seed & Ref. AUC & RMIA AUC & TPR@1\%FPR\\
\midrule
Last layer & shared (default) & 0.7439 & 0.7307 & 0.092\\
 & 123 & 0.5021 & 0.5041 & 0.011\\
 & 7 & 0.5011 & 0.5018 & 0.011\\
 & 11 & 0.5030 & 0.5026 & 0.008\\
 & 12 & 0.5173 & 0.5194 & 0.004\\
 & 13 & 0.5070 & 0.5063 & 0.008\\
 & changed, mean $\pm$ sd & $0.506\pm0.007$ & $0.507\pm0.007$ & $0.008\pm0.003$\\
 & noise only, 11 & 0.5030 & 0.5027 & 0.008\\
 & noise only, 12 & 0.5174 & 0.5196 & 0.004\\
 & order only, 11 & 0.7448 & 0.7264 & 0.074\\
 & order only, 12 & 0.7281 & 0.7183 & 0.069\\
\midrule
Full fine-tuning & shared (default) & 0.5826 & 0.5925 & 0.041\\
 & 123 & 0.4978 & 0.4989 & 0.010\\
 & 7 & 0.5091 & 0.5088 & 0.014\\
 & 11 & 0.5140 & 0.5127 & 0.014\\
 & 12 & 0.4959 & 0.4986 & 0.007\\
 & 13 & 0.5173 & 0.5202 & 0.018\\
 & changed, mean $\pm$ sd & $0.507\pm0.010$ & $0.508\pm0.009$ & $0.013\pm0.004$\\
 & noise only, 11 & 0.5140 & 0.5129 & 0.014\\
 & noise only, 12 & 0.4959 & 0.4988 & 0.007\\
 & order only, 11 & 0.5879 & 0.5985 & 0.034\\
 & order only, 12 & 0.5818 & 0.5933 & 0.035\\
\bottomrule
\end{tabular}
\end{table}

\begin{figure}[t]
\centering
\includegraphics{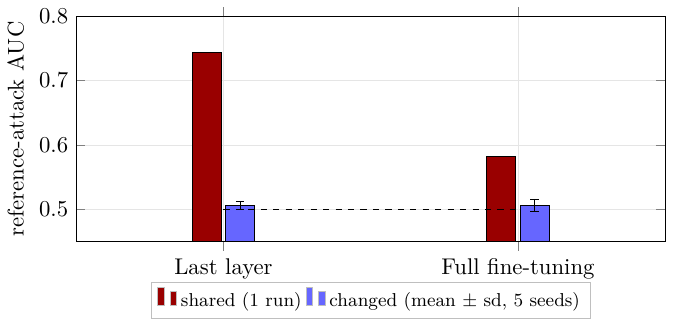}
\caption{Reference-attack AUC for Pythia-1B on GitHub at \e{0.1}, when the shadow's seed is shared (one run) or changed (mean and standard deviation over five seeds). The dashed line marks chance.}
\label{fig:1b}
\end{figure}

Pythia-160m is a small model, so we repeat the comparison with Pythia-1B on GitHub at \e{0.1}, using one shared-seed run and five changed shadow seeds per setting (Table~\ref{tab:1b}). For the last layer, the shared-seed RMIA AUC is 0.731. This is close to the 0.74 that the benchmark paper reports for the same setting (RMIA with a shadow, GitHub validation, head fine-tuning, Pythia-1B, \e{0.1}; Table~3 of~\cite{marek}). Once we change the shadow seed, it drops to $0.507\pm0.007$ (five seeds, range 0.502 to 0.519). The reference-attack AUC likewise falls from 0.744 to $0.506\pm0.007$ (range 0.501 to 0.517), and the TPR at 1\% FPR goes from 0.092 to $0.008\pm0.003$. For full fine-tuning the effect is smaller but clear, with the reference-attack AUC falling from 0.583 to $0.507\pm0.010$ (range 0.496 to 0.517; Figure~\ref{fig:1b}). The loss control is 0.514 in both settings. Although we have only a single run for the shared arm, the five changed seeds lie close together near chance, and the drop is far larger than the spread between them.

We also run the noise-only and order-only arms on Pythia-1B, with two seeds each, and find the same result as on Pythia-160m (Table~\ref{tab:1b}). With only the noise stream changed, the reference-attack AUC is 0.510 for the last layer (mean of 0.503 and 0.517) and 0.505 for full fine-tuning (0.514 and 0.496), i.e., at the chance level of the changed-seed runs. With only the batch-order generator re-seeded, it stays at 0.737 for the last layer (0.745 and 0.728), compared to 0.744 for the shared run, and at 0.585 for full fine-tuning (0.588 and 0.582), compared to 0.583. The TPR at 1\% FPR agrees. For the last layer it is 0.092 in the shared run, 0.006 with the noise changed and 0.072 with the order changed. For full fine-tuning the corresponding values are 0.041, 0.010 and 0.034. The shared DP noise therefore also explains the inflation at the model size used by the benchmark. With two seeds per arm, however, this should be read as a consistent pattern rather than a precise estimate.

\subsection{LoRA and prefix tuning}
\label{sec:peft}

\begin{table}[t]
\centering
\caption{LoRA and prefix tuning for Pythia-1B on GitHub, when the shadow's seed is shared with the target or changed. Changed-seed entries are mean $\pm$ standard deviation over three seeds, and shared entries are single runs. The last column is the RMIA AUC that the benchmark paper reports for the same setting (Table~3 of~\cite{marek}). Its runs use tuned configurations (prefix length 64, LoRA rank 8, searched learning rate, epochs and batch size), which differ from our launcher defaults (prefix length 10, LoRA rank 16, one epoch). We ran \e{0.1} on an NVIDIA L4 and \e{8} on an A100, and always compare shared and changed seeds on the same GPU type.}
\label{tab:peft}
\small
\begin{tabular}{@{\hspace{6pt}}llcccc@{\hspace{6pt}}}
\toprule
Method & $\eps$ & Seed & Ref. AUC & RMIA AUC & Published RMIA\\
\midrule
LoRA & 0.1 & shared & 0.665 & 0.622 & 0.52\\
 & & changed & $0.510\pm0.003$ & $0.509\pm0.003$ & \\
 & 8 & shared & 0.724 & 0.728 & 0.74\\
 & & changed & $0.608\pm0.006$ & $0.612\pm0.008$ & \\
\midrule
Prefix & 0.1 & shared & 0.562 & 0.505 & 0.63\\
 & & changed & $0.507\pm0.004$ & $0.508\pm0.004$ & \\
 & 8 & shared & 0.590 & 0.597 & 0.93\\
 & & changed & $0.569\pm0.004$ & $0.575\pm0.002$ & \\
\bottomrule
\end{tabular}
\end{table}

Next, we look at the benchmark's two parameter-efficient methods, LoRA and prefix tuning, and at a weaker privacy level. We use Pythia-1B on GitHub at \e{0.1} and \e{8}, and keep the released launcher's default configuration, i.e., prefix length 10, LoRA rank 16 with $\alpha{=}32$, and one epoch at learning rate $10^{-3}$, without any search. The benchmark's appendix reports different settings (prefix length 64, LoRA rank 8 with $\alpha{=}16$, and a random search over learning rate, epochs and batch size), so our configurations for these methods differ from theirs. For each setting we run one shared seed and three changed shadow seeds (11, 12 and 13). Table~\ref{tab:peft} shows the means and standard deviations, and all runs are listed in Appendix~\ref{app:peft}.

For LoRA, the shared seed inflates the attack at both budgets. At \e{0.1}, the RMIA AUC is 0.622 with a shared seed and $0.509\pm0.003$ with a changed seed (0.665 and $0.510\pm0.003$ for the reference attack), which is the chance level that we saw for the last layer. At \e{8}, it is 0.728 compared to $0.612\pm0.008$ (0.724 and $0.608\pm0.006$ for the reference attack). We ran the shared seed at \e{8} on a second type of GPU as well and obtained 0.727 (Appendix~\ref{app:peft}). Unlike at \e{0.1}, the changed-seed AUC at \e{8} is well above 0.5. Our runs do not tell us how much of this remaining signal an attacker without the noise would also obtain. The single-model ceiling is 0.9997 at \e{8} and does not help here, and the loss control is at 0.514. Our runs do show, however, that sharing the seed adds about 0.11 AUC on top of it.

For prefix tuning, the effect is small. At \e{0.1}, the reference-attack AUC is 0.562 with a shared seed and $0.507\pm0.004$ with a changed one. However, the RMIA AUC is 0.505 and $0.508\pm0.004$, so there is no inflation for the stronger attack. At \e{8}, the shared seed gives 0.590 (reference) and 0.597 (RMIA), compared to $0.569\pm0.004$ and $0.575\pm0.002$, which is a gap of about 0.02. The inflation thus depends on the adaptation method, and with these default settings a shared seed overstates the attack most for the last layer and for LoRA. The last column of Table~\ref{tab:peft} shows the RMIA AUC published by the benchmark for the same setting, which we discuss in Section~\ref{sec:case}.

\subsection{Other datasets and the ranking of methods}
\label{sec:datasets}

\begin{table}[t]
\centering
\caption{RMIA AUC for Pythia-1B on three Pile subsets, when the shadow's seed is shared with the target or changed. Shared entries are single runs, and changed entries are mean $\pm$ standard deviation over three shadow seeds (five for the last layer on GitHub at \e{0.1}). The gap is shared minus changed. The last column is the RMIA AUC for the same setting in Table~3 of~\cite{marek}, whose runs use tuned configurations that differ from our launcher defaults.}
\label{tab:datasets}
\small
\begin{tabular}{@{\hspace{6pt}}lllcccc@{\hspace{6pt}}}
\toprule
Method & $\eps$ & Dataset & Shared & Changed & Gap & Published\\
\midrule
Last layer & 0.1 & GitHub & 0.731 & $0.507\pm0.007$ & $+0.224$ & 0.74\\
 & & Bookcorpus2 & 0.681 & $0.508\pm0.008$ & $+0.173$ & 0.73\\
 & & Enron & 0.635 & $0.507\pm0.008$ & $+0.128$ & 0.65\\
 & 8 & GitHub & 0.914 & $0.627\pm0.010$ & $+0.286$ & 0.80\\
 & & Bookcorpus2 & 0.857 & $0.597\pm0.004$ & $+0.260$ & 0.72\\
 & & Enron & 0.902 & $0.654\pm0.004$ & $+0.248$ & 0.57\\
\addlinespace
LoRA & 0.1 & GitHub & 0.622 & $0.509\pm0.003$ & $+0.113$ & 0.52\\
 & & Bookcorpus2 & 0.500 & $0.522\pm0.010$ & $-0.022$ & 0.52\\
 & & Enron & 0.503 & $0.504\pm0.010$ & $-0.001$ & 0.52\\
 & 8 & GitHub & 0.728 & $0.612\pm0.008$ & $+0.116$ & 0.74\\
 & & Bookcorpus2 & 0.717 & $0.613\pm0.009$ & $+0.104$ & 0.70\\
 & & Enron & 0.714 & $0.645\pm0.008$ & $+0.069$ & 0.73\\
\addlinespace
Prefix & 0.1 & GitHub & 0.505 & $0.508\pm0.004$ & $-0.003$ & 0.63\\
 & & Bookcorpus2 & 0.509 & $0.499\pm0.004$ & $+0.010$ & 0.56\\
 & & Enron & 0.599 & $0.504\pm0.016$ & $+0.095$ & 0.58\\
 & 8 & GitHub & 0.597 & $0.575\pm0.002$ & $+0.022$ & 0.93\\
 & & Bookcorpus2 & 0.629 & $0.563\pm0.006$ & $+0.066$ & 0.89\\
 & & Enron & 0.643 & $0.612\pm0.009$ & $+0.031$ & 0.88\\
\bottomrule
\end{tabular}
\end{table}

\begin{table}[t]
\centering
\caption{Ranking of the last layer (H), LoRA (L) and prefix tuning (P) by RMIA AUC, and the spread between the best and the worst of these three methods. The benchmark also includes full fine-tuning, which this table leaves out. We compare the published values~\cite{marek} with our shared-seed runs and our changed-seed runs (means of three seeds, or five for the last layer on GitHub at \e{0.1}). Our LoRA and prefix configurations differ from the benchmark's.}
\label{tab:ranking}
\small
\begin{tabular}{@{\hspace{6pt}}llcccccc@{\hspace{6pt}}}
\toprule
 & & \multicolumn{3}{c}{Order (best first)} & \multicolumn{3}{c}{Spread}\\
\cmidrule(lr){3-5}\cmidrule(lr){6-8}
Dataset & $\eps$ & Published & Shared & Changed & Published & Shared & Changed\\
\midrule
GitHub & 8 & P$>$H$>$L & H$>$L$>$P & H$>$L$>$P & 0.19 & 0.317 & 0.053\\
Bookcorpus2 & 8 & P$>$H$>$L & H$>$L$>$P & L$>$H$>$P & 0.19 & 0.228 & 0.050\\
Enron & 8 & P$>$L$>$H & H$>$L$>$P & H$>$L$>$P & 0.31 & 0.259 & 0.042\\
GitHub & 0.1 & H$>$P$>$L & H$>$L$>$P & L$>$P$>$H & 0.22 & 0.226 & 0.002\\
Bookcorpus2 & 0.1 & H$>$P$>$L & H$>$P$>$L & L$>$H$>$P & 0.21 & 0.181 & 0.023\\
Enron & 0.1 & H$>$P$>$L & H$>$P$>$L & H$>$L$>$P & 0.13 & 0.132 & 0.003\\
\bottomrule
\end{tabular}
\end{table}

So far, all of our Pythia-1B results are on GitHub. We now repeat the last-layer, LoRA and prefix-tuning runs on two more IID subsets of the Pile that the benchmark uses, Bookcorpus2 validation and Enron validation, at \e{0.1} and \e{8}. As before, we use one shared-seed run and three changed shadow seeds per setting, with the launcher defaults of Section~\ref{sec:peft}. We also add the last layer at \e{8} on GitHub. Table~\ref{tab:datasets} summarises the results, and Appendix~\ref{app:datasets} lists every run on the two new subsets.

\paragraph{Results across datasets} At \e{8}, the gap between the shared-seed and the changed-seed RMIA AUC is largest for the last layer (0.25 to 0.29), smaller for LoRA (0.07 to 0.12) and smallest for prefix tuning with the launcher's default settings (0.02 to 0.07). This order is the same on all three datasets. As we show in Section~\ref{sec:case}, however, the gap for a tuned prefix configuration is 0.23. At \e{0.1}, the last layer still shows gaps of 0.13 to 0.22, but the picture for LoRA and prefix tuning is less uniform. The reference attack is inflated on all three datasets, by 0.055 to 0.155 AUC, whereas RMIA is inflated only for LoRA on GitHub (0.113) and for prefix tuning on Enron (0.095). We do not have an explanation for this difference between the two attacks.

\paragraph{Ranking of methods} The benchmark uses its audit to compare adaptation methods, so we also check how a shared seed changes such a comparison (Table~\ref{tab:ranking}). At \e{8} with a shared seed, the order is last layer, LoRA, prefix tuning on all three datasets. With changed seeds we get the same order on GitHub and Enron, while on Bookcorpus2 the first two swap places (0.613 for LoRA and 0.597 for the last layer). The order is thus mostly preserved, but the differences are not. The shared seed widens the spread between the best and the worst method by a factor of four to six, from 0.04--0.05 to 0.23--0.32. At \e{0.1}, the shared-seed spread is 0.13 to 0.23. With independent seeds the three methods differ by at most 0.023, or about two seed standard deviations, and cannot be ranked at all. A comparison made with a shared seed therefore exaggerates the differences between methods. These results hold for the launcher's default configurations, and we repeat the comparison with tuned ones in Section~\ref{sec:case}.

\subsection{What does this mean for the DP guarantee?}

Consider a single model trained with an $\eps$-DP mechanism. The true-positive rate of any membership test on this model is at most $e^{\eps}$ times its false-positive rate, and a complementary bound holds for the false-negative rate. Together, they limit the area under the ROC curve to $e^{\eps}/(1+e^{\eps})$ (Appendix~\ref{app:ceiling}), which is 0.525 at \e{0.1}, 0.731 at \e{1} and 0.9997 at \e{8}. Our shared-seed AUCs of 0.677 and 0.821 exceed this ceiling at \e{0.1} and \e{1}, and so do the shared-seed TPRs at 1\% FPR (Figure~\ref{fig:tpr}).

At first sight this may look like a violation of DP, but it is not. A shadow trained with the target's noise depends on the target's training randomness, and not only on the released model, so the attack is outside the threat model of the guarantee. We take the excess as evidence that the audit uses information that the guarantee does not cover, not as evidence against DP-SGD.

The ceiling also has limits. Strictly, it applies to tests that use the released target model and independent side information. In the benchmark, however, the shadow is trained on the complement of the target's data split, so even an independent shadow carries some information about membership. For this reason, we treat the ceiling as a reference line, not as a theorem about the attack. In our experiments this extra information seems to be small, since the AUCs with independent noise (0.509, 0.547 and 0.591) are below the ceiling at all budgets and the loss control is near 0.5. Moreover, at \e{8} the shared-seed AUC (0.857) is itself below the ceiling, so the DP bound alone cannot reveal that it is inflated. Here we need the comparison with the independent-noise arm (0.59), which shows that the shared-seed attack is much stronger than what an attacker without the noise obtains.

\subsection{Two more model families}
\label{sec:neo}

\begin{table}[t]
\centering
\caption{AUC for GPT-Neo 125M and OLMo 1B on GitHub at \e{8}, when the shadow's seed is shared with the target or changed. Changed-seed entries are mean $\pm$ standard deviation over three seeds, and shared entries are single runs. Values are rounded to three decimals.}
\label{tab:neo}
\small
\begin{tabular}{@{\hspace{6pt}}lcccc@{\hspace{6pt}}}
\toprule
 & \multicolumn{2}{c}{Reference attack} & \multicolumn{2}{c}{RMIA}\\
\cmidrule(lr){2-3}\cmidrule(lr){4-5}
Model, method & shared & changed & shared & changed\\
\midrule
GPT-Neo, last layer & 0.899 & $0.638\pm0.008$ & 0.900 & $0.638\pm0.008$\\
GPT-Neo, LoRA & 0.667 & $0.605\pm0.005$ & 0.664 & $0.605\pm0.006$\\
OLMo, last layer & 0.875 & $0.625\pm0.002$ & 0.877 & $0.628\pm0.002$\\
\bottomrule
\end{tabular}
\end{table}

All models so far belong to the Pythia family. To check that our findings are not specific to it, we repeat the last-layer and LoRA runs with GPT-Neo 125M~\cite{gptneo} and the last-layer runs with OLMo 1B~\cite{olmo}, both on GitHub at \e{8}. We use one shared-seed run and three changed shadow seeds per cell, and otherwise the launcher defaults of Section~\ref{sec:peft}. One difference is that GPT-Neo and OLMo tie the output layer to the input embeddings, so training the last layer also updates the embeddings. We did not separate the two.

We did not record the checkpoint identifiers of these runs when we made them, so we cannot verify which checkpoints the entries of Table~\ref{tab:neo} come from. We therefore rerun the last-layer cell of each model with a recorded identifier, using one shared-seed run and one changed seed (11). For GPT-Neo, \texttt{EleutherAI/gpt-neo-125m} at revision \texttt{21def0189f57} gives RMIA AUCs of 0.899 (shared) and 0.637 (changed), compared to 0.900 and $0.638\pm0.008$ in the table. For OLMo, \texttt{allenai/OLMo-1B-hf} at revision \texttt{aee7752d9c08} gives 0.877 and 0.632, compared to 0.877 and $0.628\pm0.002$. The shared-seed values are thus reproduced. The changed-seed value for OLMo is 0.004 above the mean in the table. This is outside the spread of 0.002, but similar in size to the variation across seeds in our other settings. The OLMo rerun uses transformers 4.44.2, because the version pinned by the benchmark (4.38.2) cannot load this checkpoint.

As shown in Table~\ref{tab:neo}, the shared seed inflates the RMIA AUC of GPT-Neo by 0.26 for the last layer and by 0.06 for LoRA. The order of the methods is the same as for Pythia-1B at \e{8}, where the gap is 0.25 to 0.29 for the last layer and 0.07 to 0.12 for LoRA (Section~\ref{sec:datasets}). For OLMo 1B, the last-layer inflation is 0.25 (0.877 compared to 0.628), in line with Pythia-1B and GPT-Neo. The effect is therefore not specific to the Pythia family or its pre-training corpus, at least for the last layer, and for LoRA in GPT-Neo. We did not run prefix tuning, \e{0.1} or any other dataset for either model, and we did not run LoRA for OLMo.

\subsection{Case study: the benchmark's published values}
\label{sec:case}

The benchmark's released launcher trains target and shadow with the same default seed, and the paper does not state which seeds were used. This makes it a natural case for asking whether the problem shows up in a published audit. We compare our two arms with the RMIA AUCs that the paper reports for Pythia-1B on GitHub, Bookcorpus2 and Enron (Table~3 of~\cite{marek}). Since the runs above use the launcher defaults and not the benchmark's tuned configurations (prefix length 10 instead of 64, LoRA rank 16 instead of 8, and no search), we do not expect the absolute values to agree. We first make the comparison with these defaults and then, at \e{8} on GitHub, with settings tuned to the benchmark's validation losses.

\paragraph{Default configurations} In some settings, the published values are much closer to our shared arm. For the last layer at \e{0.1}, the published RMIA AUCs on GitHub, Bookcorpus2 and Enron are 0.74, 0.73 and 0.65. They are within 0.05 of our shared-seed values (0.731, 0.681 and 0.635), and 0.14 to 0.23 above our changed-seed value (0.51). For LoRA at \e{8}, the published 0.74, 0.70 and 0.73 are within 0.02 of our shared-seed values (0.728, 0.717 and 0.714), and 0.09 to 0.13 above our changed-seed values (0.612, 0.613 and 0.645). Prefix tuning at \e{0.1} on Enron also favours the shared arm, with 0.58 published compared to 0.599 (shared) and 0.504 (changed).

This is not the case everywhere. The changed-seed arm is clearly closer in two cells, the last layer at \e{8} on Enron and LoRA at \e{0.1} on GitHub. In the remaining cells, either both arms agree with the published value or neither does. Both agree for LoRA at \e{0.1} on Bookcorpus2 and Enron, where everything is near 0.5. Neither agrees for prefix tuning at \e{8}, where the published 0.88 to 0.93 is far above both arms, or for the last layer at \e{8} on GitHub and Bookcorpus2. The same holds for prefix tuning at \e{0.1} on GitHub, where the published 0.63 is above both of our values (0.505 and 0.508), and on Bookcorpus2, where the published 0.56 is above 0.509 and 0.499. The agreements above are consistent with a shared seed in the published runs, but they do not establish it, as these configurations are untuned and several cells match neither arm.

\begin{table}[t]
\centering
\caption{RMIA AUC for Pythia-1B on GitHub at \e{8} with tuned configurations. We compare the benchmark's published value with our shared-seed arm (mean of three runs for prefix tuning and LoRA and of four for the last layer, with seeds as described in the text) and our changed-seed arm (mean $\pm$ standard deviation over three seeds). Prefix tuning and LoRA use the tuned settings described in the text. For the last layer, the grid search chose the launcher defaults, which are 0.025 above the benchmark's validation loss.}
\label{tab:tuned}
\small
\begin{tabular}{@{\hspace{6pt}}lcccc@{\hspace{6pt}}}
\toprule
Method & Published & Shared & Changed & Gap\\
\midrule
Prefix tuning (tuned) & 0.93 & 0.901 & $0.672\pm0.007$ & 0.229\\
LoRA (tuned) & 0.74 & 0.717 & $0.611\pm0.013$ & 0.106\\
Last layer (tuned) & 0.80 & 0.911 & $0.627\pm0.010$ & 0.283\\
\bottomrule
\end{tabular}
\end{table}

\paragraph{Tuned configurations} To get closer to the benchmark, we also run its own settings for prefix tuning (prefix length 64) and LoRA (rank 8, $\alpha{=}16$) with Pythia-1B on GitHub at \e{8}. For each method, we tune the target's learning rate and number of epochs over a small grid, until its validation loss is close to the value that the benchmark reports for this setting (1.557 for prefix tuning and 1.572 for LoRA; Table~26 of~\cite{marek}). In doing so, we look only at the validation loss, not at the attack results. For LoRA, a learning rate of 0.001 and one epoch give a loss of 1.564. For prefix tuning, none of the seven trials in our grid came within 0.01 of the published loss. The closest one, with a learning rate of 0.005 and five epochs, reached 1.588, so this match is only approximate.

We follow the same procedure for the last layer, where the benchmark reports 1.573. Of six trials (learning rates 0.001 to 0.01, one to three epochs), the launcher default was the closest, with a learning rate of 0.001, one epoch and a loss of 1.598, i.e., 0.025 above the target. Longer or faster training made the loss worse. We therefore keep the launcher defaults for the last layer, and this match is approximate as well.

With these settings, we run the shared-seed shadow and three changed seeds (Table~\ref{tab:tuned}). To see how much the shared-seed value varies, we also repeat the shared-seed pair. For the last layer, we do this three more times, once with the same seed on a different GPU (an NVIDIA L4 instead of an A100, with rewritten attack scripts), and twice with new seeds for both models (101 and 102, again on the L4). The four shared-seed RMIA AUCs are 0.914, 0.906, 0.912 and 0.910, with a mean of 0.911 and a range of 0.008. The gap of 0.28 to the changed-seed arm is far larger than this run-to-run spread. For LoRA and prefix tuning, we run the same two new-seed replicates. The shared-seed RMIA AUCs are 0.714, 0.718 and 0.719 for LoRA (range 0.005), and 0.900, 0.895 and 0.908 for prefix tuning (range 0.013). The shared-seed value is thus stable to about 0.01 for every method, an order of magnitude less than the gaps. The shared column of Table~\ref{tab:tuned} is the mean of these runs.

Averaged over these runs, the shared seed inflates the RMIA AUC by 0.23 for tuned prefix tuning, by 0.11 for tuned LoRA and by 0.28 for the last layer. With the launcher defaults, the inflation for prefix tuning was only 0.02 (Section~\ref{sec:datasets}). The size of the effect thus depends on the configuration, and one should not conclude from the default runs that prefix tuning is nearly immune to a shared seed. For both prefix tuning and LoRA, the shared-seed value is within 0.03 of the published one, while the changed-seed value is 0.13 to 0.26 below it. For the last layer, the published value (0.80) lies between our two arms and is not close to either.

\paragraph{The published ranking} On GitHub at \e{8}, among the three methods that we run, the benchmark ranks prefix tuning first, then the last layer, then LoRA (0.93, 0.80 and 0.74), with a spread of 0.19. With a shared seed, we get the same spread of 0.19 (0.911 to 0.717, means of three or four runs), but a different order, as the last layer (0.911) is slightly above prefix tuning (0.901). This difference is about as large as the range of the replicates. With changed seeds, we get the published order (0.672 for prefix tuning, 0.627 for the last layer and 0.611 for LoRA), although the last layer and LoRA differ by only about one seed standard deviation. The spread, however, is now only 0.06. The spread of the published values thus agrees with our shared-seed arm and their order with our changed-seed arm, so our runs do not decide between the two. We also do not know the benchmark's seeds, and we match its validation loss only approximately (to within about 0.03 for each method). We therefore do not claim that the published ranking is wrong. Our runs show that the spread between methods becomes much smaller when the shadow's noise is independent.

\subsection{A standalone replication in PyTorch and Opacus}
\label{sec:standalone}

\begin{table}[t]
\centering
\caption{Standalone check in PyTorch and Opacus. We show the reference-attack AUC as mean $\pm$ standard deviation over 10 trials, with 16 shadows per arm. The noise correlation is between the realised noise tensors of the target and the first shadow. ``Same batches'' is the fraction of steps in which the shadow's batch (as positions in its half) equals the target's, which we log only for the last three arms. These three arms use explicit generators for the sampler and the noise and share one common target, which is trained in the same way and differs from the target of the first three arms, so their AUCs are not directly comparable to those of the first three. ``Ceiling'' is the maximum AUC of any test on a single $\eps$-DP model.}
\label{tab:standalone}
\small
\begin{tabular}{@{\hspace{6pt}}llcccc@{\hspace{6pt}}}
\toprule
$\eps$ & Arm & AUC & Noise correlation & Same batches & Ceiling\\
\midrule
0.1 & \shared & $0.549\pm0.012$ & $1.0000$ &  & 0.525\\
0.1 & \texttt{noise\_only} & $0.505\pm0.008$ & $0.002$ &  & \\
0.1 & \texttt{changed} & $0.506\pm0.012$ & $-0.000$ &  & \\
0.1 & \texttt{order\_only} & $0.509\pm0.017$ & $0.002$ & 1.000 & \\
0.1 & \texttt{shared\_x} & $0.545\pm0.006$ & $1.0000$ & 1.000 & \\
0.1 & \texttt{noise\_only\_x} & $0.545\pm0.006$ & $1.0000$ & 0.000 & \\
\midrule
1 & \shared & $0.563\pm0.015$ & $1.0000$ &  & 0.731\\
1 & \texttt{noise\_only} & $0.533\pm0.013$ & $0.002$ &  & \\
1 & \texttt{changed} & $0.529\pm0.016$ & $-0.000$ &  & \\
1 & \texttt{order\_only} & $0.533\pm0.013$ & $0.002$ & 1.000 & \\
1 & \texttt{shared\_x} & $0.561\pm0.008$ & $1.0000$ & 1.000 & \\
1 & \texttt{noise\_only\_x} & $0.564\pm0.006$ & $1.0000$ & 0.000 & \\
\bottomrule
\end{tabular}
\end{table}

Does the effect depend on the benchmark's code, or on the Hugging Face \texttt{Trainer}? To find out, we write a standalone script in plain PyTorch with Opacus 1.6.0~\cite{opacus} that uses none of the benchmark's code. We train a target and 16 shadow models per arm with DP-SGD on random halves of a pool of 1700 images (scikit-learn~\cite{sklearn} digits, $8\times8$). Each model has a logistic-regression head and is trained with clipping norm 1.0, batch size 64, 8 epochs and $\delta{=}10^{-5}$. We score the models with the reference attack.

We first compare three arms. In \shared, the shadow gets the target's global seed. In \texttt{noise\_only}, the shadow keeps this seed but passes its own \texttt{noise\_generator} to Opacus. In \texttt{changed}, the shadow gets a different global seed. The data halves have equal size here, but \texttt{noise\_only} still does not share the batch order. If no generator is given, Opacus draws both the Poisson batches and the noise from one global stream. The target's batches are then interleaved with its noise draws, while the shadow's are not. When we check the realised batches, \texttt{noise\_only} matches the target's in about 1\% of the steps, \shared{} in all of them and \texttt{changed} in none.

To test an identical order directly, we add three arms in which every model gets one explicit generator for the batch sampler and another for the noise. In \texttt{order\_only}, the shadow has the target's sampler seed, but its own noise generator. In \texttt{shared\_x}, it has the same sampler and noise seeds, which serves as a control. In \texttt{noise\_only\_x}, it has the same noise seed, but its own sampler seed. All three arms use the target's global seed and therefore share its initialisation. The three arms also share one common target, which differs from the target of the first three arms. It is trained in the same way, with sampler seed $b$ and noise seed $b{+}500$, where $b$ is the global seed of the trial. We repeat everything in 10 trials, each with its own targets and data split. As before, we log the noise that Opacus draws at every step by wrapping the function that generates it.

Table~\ref{tab:standalone} shows the results. In the first three arms, a shared seed makes the shadow's noise tensors exactly equal to the target's (correlation 1.0000, largest difference 0), while with either fix the correlation is about 0. The \shared{} arm has a higher AUC than the \texttt{changed} arm in all 10 trials at both budgets. The mean difference is 0.042 at \e{0.1} and 0.034 at \e{1}, with standard errors of 0.004 and 0.003. Giving the shadow only its own noise generator removes essentially the whole gap, as the AUC falls by 0.043 and 0.030 compared to \shared. At \e{0.1}, the mean of the \shared{} arm is above the single-model ceiling, and the other two arms are below it. At \e{1}, the ceiling is 0.731 and flags nothing.

The other three arms separate the order from the noise. With an identical batch order and independent noise (\texttt{order\_only}), the AUC stays near the level of the changed-seed arms, with 0.509 at \e{0.1} and 0.533 at \e{1}. For a direct comparison, we use only the arms that have the same target, since the first three arms use a different one. With identical noise, the AUC is higher than for \texttt{order\_only} in all 10 trials, no matter whether the order is identical (\texttt{shared\_x}) or different (\texttt{noise\_only\_x}). The increase is 0.036 for both arms at \e{0.1}, and 0.028 and 0.031 at \e{1}, with standard errors of 0.003 to 0.004. In this setting, the noise alone therefore accounts for the inflation, and an identical order adds nothing to it. The \texttt{order\_only} arm also shares the target's initialisation and shows no inflation, so initialisation alone does not produce it either, at least for a linear head.

This replication has clear limits. The absolute effect is small, with AUCs of 0.51 to 0.56 and a TPR at 1\% FPR near chance. The data are also small, and we used one attack and one library version, and ran everything on a CPU. Moreover, a small convolutional network trained from scratch on the same data showed no clear effect. Over three trials, its AUC at \e{1} was 0.535 for \shared{} and 0.518 for both \texttt{noise\_only} and \texttt{changed}, and there was no difference at \e{0.1}, where the model was near chance. Our interpretation is that shared noise matters when the shadow's training path stays close to the target's, as in last-layer and LoRA adaptation, and not when the two paths drift apart. We did not test this directly.

\subsection{How other public audit tools seed their models}
\label{sec:tools}

\begin{table}[t]
\centering
\caption{How public tools seed the DP-SGD runs of target and shadow (or of neighbouring datasets), based on reading their code.}
\label{tab:tools}
\small
\begin{tabular}{@{\hspace{4pt}}>{\raggedright\arraybackslash}p{4.6cm}>{\raggedright\arraybackslash}p{3.1cm}>{\raggedright\arraybackslash}p{4.4cm}>{\raggedright\arraybackslash}p{2.2cm}@{\hspace{4pt}}}
\toprule
Repository (commit) & DP training & Seeding & Shares noise by default\\
\midrule
ml-privacy-meter~\cite{mlpm} (\texttt{e384af8}) & Opacus & one seed per process, models trained in sequence & no\\
privacy-estimates~\cite{privest} (\texttt{66d2d45}) & Opacus & base seed + artifact index, same base seed for target and shadow stages & \textbf{yes} (read, not run)\\
Aerni et al.~\cite{aerni,misleading} (\texttt{b2868d3}) & Opacus fork & distinct seed per model & no\\
tensorflow/privacy~\cite{tfprivacy} \texttt{audit\_2020} (\texttt{3e09722}) & TF DP-SGD & seed $i$ and $n{+}i$ for the two datasets & no\\
\addlinespace
tensorflow/privacy \texttt{mi\_lira\_2021}~\cite{lira} (\texttt{3e09722}) & none & optional seed & not applicable\\
jax\_privacy~\cite{jaxprivacy} auditing (\texttt{7b0f9ce}) & none (scores only) & bootstrap seed only & not applicable\\
PrivAuditor~\cite{privauditorrepo} (\texttt{03f6585}) & none, no shadows & --- & not applicable\\
\addlinespace
Marek et al.~\cite{marek} (\texttt{48ab5a0}) & HF \texttt{Trainer}, Opacus & \seed{} 42 for all models & \textbf{yes}\\
\bottomrule
\end{tabular}
\end{table}

Whether a shared default is common is a different question. To get a first idea, we read the seeding code of seven public repositories, i.e., the benchmark and six others, at the commits listed in Table~\ref{tab:tools}. The table has two entries for tensorflow/privacy, which contains two separate audits. We only read the code and did not run it.

The benchmark that we study uses one default seed for the target and every shadow. In \texttt{privacy-estimates}, the target game and the shadow-statistics stage both train artifact $i$ with the seed (base seed $+\,i$), and both use the same base seed. Its DP image trainer passes this seed to the Opacus noise generator, so target $i$ and shadow $i$ appear to receive the same noise whenever shadow statistics are used, as with RMIA. Its GPT-2 trainer does not use DP, but the repository also ships an example that fine-tunes RoBERTa with DP through Hugging Face and audits it with RMIA and shadow models, using the same seeding. The example may not run at this commit. Of the other three entries that train DP models, \texttt{ml-privacy-meter} would share noise after a one-line change (re-seeding before each model), and the other two give each model a different seed or let a global generator advance between models. The remaining three entries do not train DP models, so the question does not apply to them. Our sample is small, and we do not know how unpublished audit code behaves. The RoBERTa example is close to our setting, which suggests that the pitfall is not specific to the benchmark. The evidence supports calling a shared seed an easy pitfall, but it does not tell us how common it is.

\section{Recommended protocol}
\label{sec:protocol}

Based on these results, we recommend the following checks as a sanity protocol for shadow-model audits of DP training. They are not a validated standard, as we have tested them in only one code base. Some of them also need access to the training code, to log generator states and noise values.
\begin{enumerate}[itemsep=2pt]
\item Draw the DP noise seed of every shadow model independently of the target and of the other shadow models. In particular, never use the default seed for both the target and a shadow.
\item Before training starts, log a fingerprint of the CPU and CUDA random-number generator states (we log a checksum of each), and check that each shadow's CUDA fingerprint differs from the target's. Where possible, also log a few thousand noise values per step and check that the target's and the shadows' standardised noise is uncorrelated.
\item Report the single-model $\eps$-DP ceiling next to the shadow-based AUCs. A result above the ceiling is a sign that the audit shares randomness with the target. This check is informative only at small $\eps$, since the ceiling is 0.525 at \e{0.1} but 0.9997 at \e{8}, and passing it does not show that the audit is clean.
\item Report results over several shadow seeds and, where possible, compare a shared and an independent seed as a sanity check.
\end{enumerate}

\section{Limitations and discussion}
\label{sec:limits}

Although the effect of shared noise is large in many of our experiments, these experiments have several limits. Most importantly, our claim is about audit design, and we test it in the benchmark's released code with its default configuration. We did not establish which seeds produced the published numbers. We reproduced the benchmark's tuned settings only approximately, and only for prefix tuning, LoRA and the last layer on GitHub at \e{8}. The validation loss of our tuned prefix run is 0.031 above the published one, and that of the closest last-layer trial is 0.025 above. All other cells use the launcher defaults. Our comparison of methods is therefore not a full replication of theirs, and the published numbers neither show nor exclude a shared seed (Section~\ref{sec:case}). Only the authors' configuration and seeds could resolve this. Moreover, we cover three of the six datasets in the benchmark (GitHub, Bookcorpus2 and Enron, all IID Pile subsets). We did not run the out-of-distribution ones (SAMSum and GermanWiki), and we did not run full fine-tuning of Pythia-1B beyond \e{0.1}.

The general mechanism, i.e., that a shared seed gives the shadow the target's noise, follows from how DP-SGD draws its noise. However, we have measured its effect at scale in only one code base. We did so for Pythia models with the last layer, LoRA, prefix tuning and, at \e{0.1}, full fine-tuning, and, at \e{8} only, for GPT-Neo 125M with the last layer and LoRA and for OLMo 1B with the last layer. Our standalone script reproduces the effect only on a small problem with a linear head (Section~\ref{sec:standalone}). We have not shown that other audits or libraries behave in the same way, and our reading of other tools' code (Section~\ref{sec:tools}) was static and covered few repositories.

\paragraph{Scale and statistics} The full grid uses Pythia-160m and last-layer adaptation. Its changed-seed arms have two seeds, and those of our Pythia-1B, GPT-Neo and OLMo runs have three in most cells, so the standard deviations over seeds are rough. The shared arm of the grid has one run per cell. The shared arm in our other experiments also has one run per cell, except for the tuned Pythia-1B cells on GitHub at \e{8}, which have three runs (prefix tuning and LoRA) or four (last layer), and the default LoRA cell mentioned below. The error bars in Figure~\ref{fig:grid} reflect variation across datasets as well as seeds. For Pythia-1B we have three Pile subsets, with the last layer, LoRA and prefix tuning at \e{0.1} and \e{8}. Each setting has one shared-seed run and three changed seeds, except for the last layer on GitHub at \e{0.1}, which has five changed seeds, and LoRA on GitHub at \e{8}, where we ran the shared seed twice on different GPUs. The replicates of the tuned configurations come on top of this. We ran full fine-tuning and the noise-only and order-only arms on GitHub only. Full fine-tuning is limited to \e{0.1}, with a single shared-seed run, five changed seeds, and two seeds for each of the noise-only and order-only arms. We did not run these two arms for LoRA or prefix tuning, so the split between noise and order is shown only for the last layer and full fine-tuning. The GPT-Neo 125M and OLMo 1B experiments (Section~\ref{sec:neo}) cover one dataset and one privacy budget, with the last layer and LoRA for GPT-Neo and only the last layer for OLMo, and one shared-seed run and three changed seeds each. The GitHub LoRA and prefix runs at \e{0.1} used an NVIDIA L4, and apart from the repeated shared-seed runs, all other Pythia-1B runs used an A100.

\paragraph{Noise and initialisation} In the benchmark's code, we compared the realised noise tensors in only one short setting (Pythia-160m, last layer, GitHub, \e{8}; Section~\ref{sec:tensors}), with 2000 logged values per step. We repeated this check once, but not for other models, methods or datasets, and rely on the generator fingerprints for the larger runs. In addition, last-layer and similar adaptations may start from identical trainable parameters in target and shadow. We did not add an arm that changes only the initialisation in the benchmark, so we cannot separate initialisation from noise beyond what \chgnoise{} and \chgorder{} show. Both of these leave the initialisation unchanged, and yet \chgnoise{} removes the effect. In the standalone replication, the \texttt{order\_only} arm shares the initialisation and shows no inflation. This supports the same conclusion for a linear head, but not for the language models.

\paragraph{Batch order} With a shared seed, target and shadow get the same noise draws but different batch orders, because their GitHub halves differ in size. We therefore did not test an identical order in the benchmark, and we cannot say whether sharing it would increase the inflation there. This would need halves of equal size. In the standalone replication, which has equal halves and a linear head, an identical order with independent noise gave no inflation, but that setting is small.

\paragraph{The ceiling} The ceiling in Figure~\ref{fig:grid} holds for pure $\eps$-DP ($\delta{=}0$) and a single DP unit. The benchmark uses a 256-token chunk as the unit and a nonzero $\delta$, so for these attacks the line is a reference and not an exact bound. In addition, as we read the code, the benchmark shuffles fixed-size batches while its accountant assumes Poisson subsampling, so the nominal $\eps$ is itself conditional~\cite{chua,lebeda}. The ceiling is exact only for the nominal $\eps$. The comparison between shared and independent shadows does not depend on it.

\paragraph{Attacks} In our main experiments, we use one shadow model and two shadow-based scores, plus the loss control. More shadow models would change the absolute AUCs, but we expect the gap between shared and independent shadows to persist.

\paragraph{The protocol} The protocol in Section~\ref{sec:protocol} is a recommendation and has not been validated. We evaluated its parts only in the benchmark's code base, with the reference attack and RMIA. We did not test it in other libraries or with other audit designs, and nobody else has used it so far. As discussed above, the ceiling check is one-sided and informative only at small $\eps$, and the noise check needs access to the training code.

\paragraph{Prior work} In our literature search, we found no earlier report of shared DP-SGD noise inflating shadow-based audits of LLM adaptations, nor of the split between noise and order. There are, however, close precedents for initialisation~\cite{cretu} and for fixed-seed noise in small learners~\cite{nikolaou}. Our search was not exhaustive, as workshop papers from late 2026 are poorly indexed and we read several papers only at the abstract level, and a concurrent paper could exist. We therefore present our finding as an error in audit design whose effect we measure in the code of a published benchmark. We do not claim a new attack, or the first report of the general idea.

\section{Conclusion}

A shadow model trained with the target's seed also gets its DP noise, and an audit that uses such a shadow no longer measures what an attacker without the noise could learn. In our experiments on DP adaptations of Pythia models, the shared noise accounts for most of the measured attack success at small privacy budgets, while re-seeding only the batch-order generator changes nothing. A direct comparison of the noise tensors shows that the shared seed gives the shadow the target's Gaussian draws, whereas the batch orders already differ in this code. At \e{8}, the inflation is large for the last layer and LoRA on three Pile subsets. For prefix tuning it is small with default settings, but large once we tune it to the benchmark's validation loss. We also see the effect on GPT-Neo 125M and OLMo 1B. A shared seed also makes adaptation methods look more different than they are. Such audits become easier to sanity-check with independent noise seeds, a generator-fingerprint and noise check and, at small privacy budgets, the single-model $\eps$-DP ceiling, although we have tested these checks in only one code base. In the released code of a recent benchmark, target and shadow share a default seed. The published values agree with our shared-seed arm in several settings and not in others, so they neither show nor exclude the problem.

In future work, we would like to run more of the benchmark with its own configurations, including its out-of-distribution datasets, try further model families, reproduce the effect at scale in a second code base, and compare the realised noise tensors beyond our one short setting. We would also like to ask the benchmark's authors which seeds the published runs used.

\section*{Reproducibility}

We ran all experiments on a single A100-40GB in Colab, except for the GitHub LoRA and prefix runs at \e{0.1}, which used an NVIDIA L4, as did the three repeats of the last-layer shared-seed run, the other replicates, and the GPT-Neo and OLMo reruns with recorded checkpoints. The standalone replication ran on a CPU. For all other experiments, we use the authors' repository at commit \texttt{48ab5a0}. The supplement contains the modified training script and its diff, the run scripts for the grid and for Pythia-1B, and the per-run attack output of the grid and of the Pythia last-layer and full fine-tuning runs. For all other runs (LoRA and prefix tuning on Pythia-1B, the other datasets, the tuned configurations, GPT-Neo and OLMo), it contains the AUC and TPR in one table. It also contains the drivers for the tuned-configuration and replicate runs and for the GPT-Neo and OLMo reruns with recorded checkpoints, the noise-probe scripts and their output, the generator-fingerprint logs, the scripts that regenerate the grid figure and tables and the case-study and model-family tables, the standalone PyTorch and Opacus script with its per-trial results, and our notes from the code reading in Section~\ref{sec:tools}. We do not include the per-record loss arrays (about 130\,GB) and the model weights, but the scripts regenerate them. For the original GPT-Neo and OLMo runs, we have neither a saved launch command nor a recorded checkpoint identifier, but we have both for the reruns in Section~\ref{sec:neo}. Rerunning the grid takes about 2--3 hours, and the Pythia-1B runs about 1--1.5 hours.

\section*{Author contributions}

M.S.U.\ conceived the study, designed and ran all experiments, analysed the results and wrote the paper. A.M.M.C.\ provided critical feedback on experiment design and reviewed the manuscript.

\appendix

\section{Per-dataset results}
\label{app:perdataset}

Table~\ref{tab:perdataset} lists the reference-attack AUC for every dataset, privacy budget and arm. We show the mean over the two shadow seeds and the sample standard deviation over those two seeds, except for the shared arm, which has a single run. The supplement contains the per-run values, the RMIA AUC, the loss-control AUC and the TPR at 1\% FPR.

\begin{table}[h]
\centering
\caption{Reference-attack AUC on each dataset (Pythia-160m, last layer), shown as mean $\pm$ std over two shadow seeds (\shared: single run).}
\label{tab:perdataset}
\small
\begin{tabular}{@{\hspace{6pt}}llcccc@{\hspace{6pt}}}
\toprule
Dataset & $\eps$ & \shared & \chgboth & \chgnoise & \chgorder\\
\midrule
arXiv & 0.1 & 0.678 & $0.504\pm0.010$ & $0.504\pm0.010$ & $0.686\pm0.003$\\
 & 1 & 0.804 & $0.541\pm0.006$ & $0.541\pm0.005$ & $0.801\pm0.010$\\
 & 8 & 0.843 & $0.584\pm0.002$ & $0.588\pm0.003$ & $0.842\pm0.003$\\
\midrule
GitHub & 0.1 & 0.674 & $0.504\pm0.006$ & $0.505\pm0.006$ & $0.673\pm0.002$\\
 & 1 & 0.841 & $0.547\pm0.005$ & $0.547\pm0.003$ & $0.832\pm0.003$\\
 & 8 & 0.880 & $0.599\pm0.003$ & $0.603\pm0.001$ & $0.873\pm0.014$\\
\midrule
HackerNews & 0.1 & 0.679 & $0.517\pm0.006$ & $0.517\pm0.006$ & $0.681\pm0.008$\\
 & 1 & 0.818 & $0.554\pm0.003$ & $0.553\pm0.003$ & $0.809\pm0.014$\\
 & 8 & 0.847 & $0.588\pm0.002$ & $0.587\pm0.003$ & $0.829\pm0.002$\\
\bottomrule
\end{tabular}
\end{table}

\section{All runs for LoRA and prefix tuning}
\label{app:peft}

Table~\ref{tab:peftall} lists every LoRA and prefix-tuning run for Pythia-1B on GitHub.

\begin{table}[h]
\centering
\caption{All LoRA and prefix-tuning runs for Pythia-1B on GitHub. We show the AUC of the reference attack and of RMIA, and the TPR at 1\% FPR of each. We ran LoRA at \e{8} with a shared seed twice, once on an NVIDIA L4 and once on an A100, and use the A100 row in Table~\ref{tab:peft}.}
\label{tab:peftall}
\small
\begin{tabular}{@{\hspace{6pt}}llccccc@{\hspace{6pt}}}
\toprule
Method & $\eps$ & Shadow seed & Ref. AUC & RMIA AUC & Ref. TPR & RMIA TPR\\
\midrule
LoRA & 0.1 & shared & 0.6651 & 0.6215 & 0.022 & 0.013\\
 & & 11 & 0.5116 & 0.5111 & 0.009 & 0.007\\
 & & 12 & 0.5065 & 0.5060 & 0.010 & 0.010\\
 & & 13 & 0.5115 & 0.5086 & 0.016 & 0.010\\
 & 8 & shared (L4) & 0.7229 & 0.7273 & 0.032 & 0.022\\
 & & shared (A100) & 0.7241 & 0.7279 & 0.035 & 0.026\\
 & & 11 & 0.6005 & 0.6033 & 0.027 & 0.027\\
 & & 12 & 0.6123 & 0.6181 & 0.024 & 0.025\\
 & & 13 & 0.6096 & 0.6151 & 0.032 & 0.021\\
\midrule
Prefix & 0.1 & shared & 0.5623 & 0.5052 & 0.009 & 0.011\\
 & & 11 & 0.5048 & 0.5065 & 0.003 & 0.007\\
 & & 12 & 0.5116 & 0.5124 & 0.014 & 0.010\\
 & & 13 & 0.5046 & 0.5057 & 0.008 & 0.010\\
 & 8 & shared & 0.5901 & 0.5968 & 0.011 & 0.013\\
 & & 11 & 0.5733 & 0.5772 & 0.014 & 0.013\\
 & & 12 & 0.5687 & 0.5729 & 0.011 & 0.010\\
 & & 13 & 0.5662 & 0.5736 & 0.014 & 0.013\\
\bottomrule
\end{tabular}
\end{table}

\section{All runs for Bookcorpus2 and Enron}
\label{app:datasets}

Table~\ref{tab:datasetsall} lists every Pythia-1B run on Bookcorpus2 and Enron.

\begin{table}[h]
\centering
\caption{AUC of all Pythia-1B runs on Bookcorpus2 validation and Enron validation. We show RMIA and the reference attack when the shadow's seed is shared with the target or changed to 11, 12 or 13. All runs used an NVIDIA A100.}
\label{tab:datasetsall}
\footnotesize
\begin{tabular}{@{\hspace{6pt}}lllcccccccc@{\hspace{6pt}}}
\toprule
 & & & \multicolumn{4}{c}{RMIA AUC} & \multicolumn{4}{c}{Reference AUC}\\
\cmidrule(lr){4-7}\cmidrule(lr){8-11}
Dataset & Method & $\eps$ & shared & 11 & 12 & 13 & shared & 11 & 12 & 13\\
\midrule
Bookcorpus2 & Last layer & 8 & 0.857 & 0.601 & 0.595 & 0.594 & 0.857 & 0.602 & 0.595 & 0.594\\
Bookcorpus2 & Last layer & 0.1 & 0.681 & 0.517 & 0.502 & 0.504 & 0.681 & 0.518 & 0.502 & 0.504\\
Bookcorpus2 & LoRA & 8 & 0.717 & 0.607 & 0.623 & 0.609 & 0.717 & 0.608 & 0.623 & 0.611\\
Bookcorpus2 & LoRA & 0.1 & 0.500 & 0.514 & 0.533 & 0.519 & 0.637 & 0.515 & 0.533 & 0.520\\
Bookcorpus2 & Prefix & 8 & 0.629 & 0.563 & 0.569 & 0.558 & 0.628 & 0.564 & 0.569 & 0.559\\
Bookcorpus2 & Prefix & 0.1 & 0.509 & 0.496 & 0.503 & 0.497 & 0.591 & 0.497 & 0.503 & 0.498\\
Enron & Last layer & 8 & 0.902 & 0.654 & 0.658 & 0.650 & 0.901 & 0.656 & 0.656 & 0.648\\
Enron & Last layer & 0.1 & 0.635 & 0.512 & 0.510 & 0.498 & 0.661 & 0.513 & 0.506 & 0.497\\
Enron & LoRA & 8 & 0.714 & 0.648 & 0.652 & 0.636 & 0.703 & 0.644 & 0.652 & 0.631\\
Enron & LoRA & 0.1 & 0.503 & 0.510 & 0.510 & 0.492 & 0.632 & 0.508 & 0.514 & 0.494\\
Enron & Prefix & 8 & 0.643 & 0.604 & 0.621 & 0.611 & 0.639 & 0.605 & 0.620 & 0.607\\
Enron & Prefix & 0.1 & 0.599 & 0.487 & 0.519 & 0.506 & 0.608 & 0.489 & 0.521 & 0.508\\
\bottomrule
\end{tabular}
\end{table}

\section{Ceiling for a single \texorpdfstring{$\eps$}{epsilon}-DP model}
\label{app:ceiling}

Here we derive the ceiling used in the main text. Consider an $\eps$-DP mechanism and any membership test with false-positive rate $f$ and true-positive rate $t$. By the hypothesis-testing characterisation of DP~\cite{dong,kairouz,wasserman}, we have $t\le e^{\eps}f$ and $1-t\ge e^{-\eps}(1-f)$. The upper envelope of the ROC curve is therefore $t(f)=\min\{e^{\eps}f,\;1-e^{-\eps}(1-f)\}$, where the two pieces meet at $f^{\star}=1/(e^{\eps}+1)$. Integrating over $f$, we obtain the largest possible AUC,
\[
\mathrm{AUC}_{\max}(\eps)=\tfrac12 e^{\eps}f^{\star2}+(1-e^{-\eps})(1-f^{\star})+\tfrac12 e^{-\eps}(1-f^{\star2})=\frac{e^{\eps}}{1+e^{\eps}},
\]
where we use $1-f^{\star}=e^{\eps}f^{\star}$ in the last step. This equals 0.525, 0.731 and 0.9997 for $\eps=0.1,1,8$, and is attained by randomized response. For $(\eps,\delta)$-DP, the same argument gives $1-(1-\delta)^2/(e^{\eps}+1)$, which is slightly higher. Since the bound applies to one DP unit, we use it only as a reference line. For $\delta=0$, the same expression is the AUC bound of Rezaei and Gao~\cite{rezaei} for attribute inference from perturbed data, and Thudi et al.~\cite{thudi} give it for the positive accuracy of a membership attack. We did not find it used as a check for shadow-model audits. We derived the $(\eps,\delta)$ form ourselves and checked it by numerical integration.

\section{Generator fingerprints}
\label{app:fingerprints}

Before training, each shadow run prints a checksum of the CPU and CUDA generator states. For GitHub at \e{0.1} with seed 101, we get:
\begin{center}
\small
\begin{tabular}{@{\hspace{6pt}}lcc@{\hspace{6pt}}}
\toprule
Arm & CPU fingerprint & CUDA fingerprint\\
\midrule
\shared & 316607 & 42\\
\chgnoise & 316607 & 101\\
\chgorder & 318282 & 42\\
\chgboth & 318282 & 101\\
\bottomrule
\end{tabular}
\end{center}
The CUDA value identifies the noise stream, which changes in \chgnoise{} and \chgboth. The CPU value identifies the batch-order stream, which changes in \chgorder{} and \chgboth. Each arm changes only the intended stream.

\end{document}